\documentclass[10pt,twocolumn,letterpaper]{article}

\usepackage{paperstyle}

\usepackage{cuted}

\usepackage{caption}
\usepackage{color}
\usepackage{array}
\usepackage{makecell}
\usepackage{algorithm}
\usepackage{algorithmic}

\graphicspath{{./}{../}}

\DeclareMathOperator*{\argmin}{arg\,min}

\definecolor{linkblue}{rgb}{0.21,0.49,0.74}
\usepackage[breaklinks,colorlinks,allcolors=linkblue]{hyperref}

\title{Object-Adaptive Scan Design for Sparse View CT Imaging}

\author{Jingsong Lin$^{1}$ \quad Obaidullah Rahman$^{2}$ \quad Gregery T. Buzzard$^{3}$\\
Amirkoushyar Ziabari$^{2}$ \quad Charles A. Bouman$^{1}$\\[4pt]
$^{1}$School of Electrical and Computer Engineering, Purdue University\\
$^{2}$Oak Ridge National Laboratory\\
$^{3}$Department of Mathematics, Purdue University}

\begin{document}
\maketitle

\begin{strip}
\centering
\includegraphics[width=1.0\textwidth]{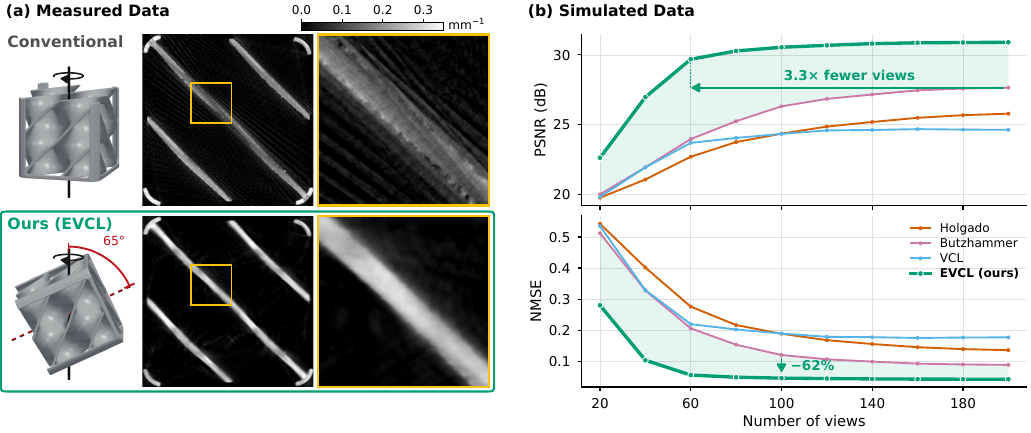}
\captionsetup{hypcap=false}
\captionof{figure}{
Object-adaptive scan design for sparse-view CT imaging:
Our method jointly selects the optimal object pose and the sparse views by minimizing our proposed Expected View Covariance Loss (EVCL).
(a) Measured data of an additively manufactured steel heat exchanger with 100 views.
The conventional approach (vertical pose, uniformly spaced views, analytic FDK reconstruction) shows strong blurring and artifacts, whereas our approach (EVCL pose tilted by $65^\circ$, EVCL-selected views, and MBIR reconstruction) is sharper with fewer artifacts.
(b) PSNR and NMSE versus number of views on simulated hip-can data.
EVCL with only 60 views outperforms the best baseline with 200 views, and at 100 views it reduces the NMSE by 62\% relative to the best baseline.
}
\captionsetup{hypcap=true}
\label{fig1:exp_results}
\end{strip}

\begin{abstract}
Computed tomography (CT) is widely used for nondestructive evaluation (NDE) in advanced manufacturing industries, but automatically designing an effective scanning strategy for enhanced inspectability remains challenging.
This paper introduces the Expected View Covariance Loss (EVCL), a scan-design metric for joint object-pose and sparse-view selection that enhances the inspectability of complex parts.
EVCL is a metric that evaluates pose and view selection, computed using a stochastic nonlinear model of the view measurements that accounts for beam hardening and measurement noise.
Unlike commonly used heuristic criteria, EVCL is a quantitative metric that is directly tied to reconstruction quality.
We also introduce a concept of operations that uses a CAD model of the object and EVCL minimization to select the optimal object pose and to choose an optimized sparse-view subset for the final CT scan.
Experimental results on simulated and measured data show that the EVCL-selected scan-design strategy outperforms existing scan-design methods and object pose selection methods through lower reconstruction error, fewer streak artifacts, clearer and sharper object edges, and more accurate dimensional measurements.
These results demonstrate that EVCL selects object poses and sparse-view subsets that improve reconstruction quality, and thus inspectability, in practical sparse-view cone-beam CT.
\end{abstract}

\section{Introduction}
\label{sec:introduction}

Computed tomography (CT) is widely used for nondestructive evaluation (NDE) of manufactured parts~\cite{iCT_review} and is particularly important for metal additive manufacturing (AM), which produces dense metal parts with complex geometries directly from their computer-aided design (CAD) models.
However, the complex geometry and high density of these parts limit their inspectability with X-ray CT~\cite{meyer2026nde}.
In practice, high-resolution scans of large or complex AM parts can take hours~\cite{iCT_time}, and even then, if the scan is not carefully designed, the inspection may fail to qualify the part for its intended application~\cite{meyer2026nde}.
Therefore, an important goal is to reduce the number of acquired projections while preserving the information needed for accurate reconstruction~\cite{zhang2019reducing,bakker2020experimental}, which motivates CT scanning strategy optimization.

For fixed-rotation-axis CT, the scanning strategy is mainly determined by two choices: how the part is oriented in the scanner (the object pose) and at which rotation angles the projections are acquired (the view subset).
These choices are coupled because changing the pose changes both the projected geometry and the X-ray path lengths of each candidate view.

For the object pose, long X-ray paths through the material increase beam hardening and measurement noise and degrade reconstruction accuracy, especially for AM parts, which are often made from dense materials.
However, the pose should also help the projections capture useful structural information, for example, by aligning long edges with the imaging geometry.
Effective pose selection therefore requires a trade-off between reducing path length and capturing structural information.

For the view subset, uniform angular sampling is simple and commonly used but does not adapt to the object geometry.
Object-dependent view selection instead seeks informative and diverse views for a particular object and has been shown to improve reconstruction quality over object-independent sampling~\cite{wu2026pge,epvs,LR2}.

Prior work on pose selection has primarily relied on heuristic measures such as X-ray path length, projection variation, or feature coverage, which are not directly tied to the final reconstruction quality, the ultimate objective of scan design (see \cref{sec:related}).
Moreover, the selected view subset should depend on the object pose, and the pose should be evaluated based on the sparse-view scan that will actually be acquired.
This motivates a unified scan-design metric for pose and sparse-view selection that directly connects the acquisition to the reconstruction loss.

\begin{figure}[t]
\centering
\includegraphics[width=\columnwidth]{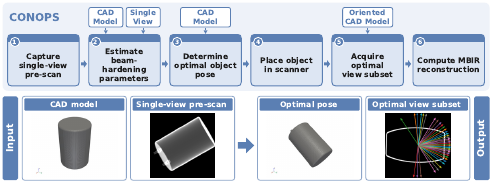}
\caption{
Concept of operations of the proposed CAD-guided scan design.
Given the CAD model of the part and a single-view pre-scan, the algorithm selects the optimal object pose and sparse-view subset.
The top row shows the detailed steps of the workflow, which are described in \cref{sec:ConOps}.
}
\label{fig:ConOps}
\end{figure}

In this paper, we introduce the Expected View Covariance Loss (EVCL), an extension of the View Covariance Loss (VCL)~\cite{vcl} that evaluates view subsets under a practical CT measurement model that includes nonlinear beam hardening and measurement noise.
We use EVCL for joint object-pose and sparse-view selection using a CAD model and a single-view pre-scan, as illustrated in \Cref{fig:ConOps}.

We make the following contributions:
\begin{itemize}
    \item Introduce EVCL, a practical and quantitative pose- and view-selection metric that is directly tied to the final reconstruction quality and accounts for real-world CT effects such as beam hardening and measurement noise.
    \item Introduce a multi-exponential beam-hardening (MEBH) model that more accurately models physical beam hardening using a single-view pre-scan.
    \item Develop a multi-resolution coordinate-descent search algorithm for rapidly optimizing EVCL over object poses and sparse-view selections.
    \item Propose a CAD-guided workflow that uses only a CAD model and a single-view pre-scan to select the object pose and sparse-view subset by minimizing EVCL.
\end{itemize}

Experimental results on simulated and measured cone-beam computed tomography (CBCT) data illustrate the effectiveness of the proposed framework.
Compared with the baselines, the resulting reconstructions exhibit fewer artifacts and sharper, more accurate edges.
On simulated data, the EVCL-selected scan recovers the ground-truth wall widths with only $40$ views, whereas every baseline has a width error in at least one direction.
On measured data, the EVCL-selected scan with only $100$ views largely avoids the strong streak artifacts that the conventional scan shows even with all $1066$ views.

\section{Related Work}
\label{sec:related}

Various object-dependent view-selection methods have been proposed, and a main category is sequential, often greedy, selection that scores each candidate view with a reconstruction or model fitted to the projections acquired so far.
Adaptive methods choose each next view by maximizing information gain~\cite{batenburg2013dynamic,dabravolski2014dynamic}, by Bayesian experimental design~\cite{helin2022edge}, with a learned policy~\cite{shen2022learning,wang2023active}, or by aligning rays with object edges~\cite{epvs}.
In computer vision, active view selection for radiance fields scores cameras by model uncertainty~\cite{pan2022activenerf,jiang2024fisherrf}, and Wu \etal~\cite{wu2026pge} extend it to tomography with a perturbed Gaussian ensemble.
Most of these scores are not derived from the reconstruction loss, and all of these methods select views one at a time rather than jointly evaluating a complete subset.
This makes them difficult to extend to the object pose, which in fixed-axis CBCT changes the projection geometry of all views at once and can only be evaluated on the complete scan.

Prior work on object pose selection has primarily used attenuation-related or geometric heuristics evaluated by simulating the scan from the CAD model.
Most methods favor poses that avoid long or highly nonuniform X-ray paths during rotation, scoring them by the path-length variation~\cite{opt_orient_path_length_2}, path-length statistics~\cite{opt_orient_path_length_3}, or the path length combined with cone-beam artifacts~\cite{opt_orient_path_length_1}.
Ito \etal~\cite{opt_orient_path_length_4} define objectives for metal, beam-hardening, and cone-beam artifacts, and Butzhammer and Hausotte~\cite{2024-tm-Butzhammer-Hausotte-r5} tilt the object on the circular trajectory and combine X-ray absorption with a Tuy-condition-inspired surface-coverage score.
These criteria either ignore how structurally informative the projections are or balance this against beam-hardening reduction heuristically, rather than deriving the trade-off from the reconstruction loss.

Other methods design more flexible source--detector trajectories, mainly for robot-based or multi-axis CT, using a task-based detectability index~\cite{fischer2016object,LR2}, wavelet-based edge information~\cite{matz2022trajectory}, or Radon-space coverage combined with artifact avoidance and collision-free accessibility~\cite{opt_orient_robot_ct_1,opt_orient_robot_ct_2}.
These methods show the value of object-dependent trajectory design but do not address fixed-axis CBCT, and their objectives are heuristic or evaluated only at user-defined features rather than directly tied to the reconstruction quality of the whole object.

\section{The Expected View Covariance Loss}
\label{sec:EVCL}

In this section, we introduce the Expected View Covariance Loss (EVCL), which serves as the metric used in later sections to determine the optimal object pose and the optimal subset of projection angles.

In~\cite{vcl}, the View Covariance Loss (VCL) was introduced as a criterion for evaluating the quality of a subset of views acquired along a fixed rotation axis.
VCL directly connects the selected view subset to reconstruction accuracy. However, it assumes deterministic view-basis functions computed from a linear and noiseless forward model and hence neglects several important physical effects that arise in practical CT systems.
First, long X-ray path lengths through dense materials lead to high attenuation and result in larger measurement noise.
Second, the polychromatic X-ray sources found on commonly available CT scanners result in nonlinear beam hardening (BH) effects, which can degrade reconstruction quality.

For this reason, we introduce the EVCL metric, which captures both noise and beam hardening.

\subsection{Theoretical Formulation of EVCL}
\label{sec:EVCLTheory}

Let $\Omega = \{\phi_0, \cdots, \phi_{K-1}\}$ denote a subset of $K$ view angles of an unknown object.
Each view is parameterized by $\phi$.
In traditional axial tomography, $\phi$ is simply the view angle.
In this paper, we use $\phi = (\alpha, \beta, \theta)$, where $(\alpha, \beta)$ specify the object pose through rotations about the $x$- and $y$-axes, and $\theta$ is the view angle about the scanner rotation axis ($z$-axis), as described in \cref{sec:PoseSearch}.

We assume that we have access to a reference object, $x$, that approximates the true object being scanned.
In our examples, $x$ is determined from a CAD model; however, it could be obtained in other ways, for example, as a reconstruction from a pre-scan of the same or a similar object.

We also assume that each selected view $\phi_k$ has a corresponding view-basis function given by $T_{\phi_k}$.
These view-basis functions can then be concatenated into a matrix given by
\begin{align}
T_{\Omega}= \left[ T_{\phi_0}, \ldots , T_{\phi_{K-1}} \right] \ .
\end{align}
Using these view-basis functions, we can then reconstruct an estimate of the reference object $x$ as
\begin{equation}
\hat{X}_{\Omega,w^*} = T_{\Omega}w^* \ ,
\end{equation}
where $w^*$ is the least-squares parameter estimate given by
\begin{equation}
w^* = \argmin_{w}\|x-T_{\Omega}w\|^2 = (T_{\Omega}^tT_{\Omega})^{-1}T_{\Omega}^tx \ .
\end{equation}

The choice of the view-basis function depends on the specific imaging geometry and the desired level of modeling fidelity.
For cone-beam CT, we choose each view-basis function to be the Feldkamp--Davis--Kress (FDK)~\cite{FDK} reconstruction generated from a single simulated projection at one angle.  To model practical CT measurement effects, we use a noisy nonlinear measurement model given by
\begin{equation}
\label{eq:projection_model}
Y_k = h(A_{\phi_k}x) + W_k,
\end{equation}
where $h(\cdot)$ denotes a nonlinear mapping that models beam hardening, and $W_k$ denotes additive measurement noise, both of which are specified in \cref{sec:BHFunction}.
We then apply FDK to obtain the view-basis elements
\begin{equation}
\label{eq:randomreconbasis}
T_{\phi_k} = \mathrm{FDK}(Y_k).
\end{equation}
With this choice, $T_{\Omega}w$ represents a linear combination of single-view FDK reconstructions, which is consistent with practical FDK reconstruction.

Unlike the deterministic view-basis functions of VCL, the view-basis functions of EVCL are random since they are generated from noisy nonlinear measurements.  That is, the randomness in \eqref{eq:projection_model} implies that $T_\Omega$ is a random vector.
Therefore, EVCL is defined as the expectation of the view covariance loss with respect to this randomness:
\begin{align}
\label{eq:EVCL}
EVCL(\Omega) \triangleq 1 - \mathbb{E}\!\left[\gamma_\Omega^t R_\Omega^{-1}\gamma_\Omega\right],
\end{align}
where
\begin{equation}
\label{eq:CorrelationMatrix}
R_{\Omega} = T_{\Omega}^t T_{\Omega}, \qquad \gamma_{\Omega} = \frac{T_{\Omega}^t x}{\|x\|} \ .
\end{equation}

The following theorem shows that EVCL is equal to the expected normalized mean squared error (ENMSE) associated with this least-squares estimate.

\noindent\textbf{Theorem 1.}
Assume that $\|x\|^2>0$ and that $T_{\Omega}^tT_{\Omega}$ is invertible with probability $1$.
Then
\begin{equation}
\label{eq:EVCLNMSE}
EVCL(\Omega) = \dfrac{\mathbb{E}\!\left[\|x-\hat{X}_{\Omega,w^*}\|^2\right]}{\|x\|^2}.
\end{equation}
A proof is provided in the supplementary material.

Theorem 1 establishes EVCL as a view-selection metric that is directly connected to reconstruction quality.
In particular, minimizing EVCL is equivalent to minimizing the expected normalized reconstruction error of the reference object within this least-squares framework.
Thus, EVCL provides a theoretically justified criterion for evaluating and selecting view subsets.

In practice, the expectation in \eqref{eq:EVCL} is approximated using Monte Carlo sampling.
Let $\{T_{\Omega,m}\}_{m=1}^M$ denote $M$ independent realizations of the random basis matrix, and let $R_{\Omega,m} = T_{\Omega,m}^t T_{\Omega,m}$ and $\gamma_{\Omega,m} = T_{\Omega,m}^t x/\|x\|$ be the corresponding quantities for each realization.
Then EVCL can be approximated by
\begin{equation}
\label{eq:EVCLapprox}
EVCL(\Omega) \approx 1 - \frac{1}{M}\sum_{m=1}^{M}\gamma_{\Omega,m}^t R_{\Omega,m}^{-1}\gamma_{\Omega,m}.
\end{equation}

\subsection{Beam-Hardening Function and Noise}
\label{sec:BHFunction}

In this subsection, we describe the beam-hardening function and the noise model used in \eqref{eq:projection_model}.  Improved accuracy in each of these can improve the accuracy of EVCL and thereby lead to better view selection.

We only consider scanned objects consisting of a single material, so that beam hardening can be modeled as a function of the projected path length through the material.
Our approach is to estimate this function directly from measured projection data, so that knowledge of the X-ray source spectrum is not required.
To do this, we take a single measured view of the object, $y_{\mathrm{meas}}$, together with the forward projection $Ax$ of the reference object aligned with this view and fit a beam-hardening model to this single-view data.

For this fit to data, we propose a novel multi-exponential beam-hardening (MEBH) function that provides a low-dimensional approximation to the underlying polychromatic X-ray attenuation model.
Our MEBH function $h_{\mathbf{c}}(\cdot)$ is defined by
\begin{equation}
\label{eq:BHfittedfunction}
h_{\mathbf{c}}(p) \triangleq -\log\!\left(\sum_{i=1}^{N} \exp\!\left(-i c_0 p - c_i\right)\right),
\end{equation}
where $p$ denotes the projected path length and $\mathbf{c} = [c_0,c_1,\ldots,c_N]^t$ denotes a parameter vector.
We fit this beam-hardening model to the single-view data $y_{\mathrm{meas}}$ by solving the least-squares problem
\begin{equation}
\label{eq:BHfit}
\mathbf{c}^\ast = \argmin_{\mathbf{c}} \left\| y_{\mathrm{meas}} - h_{\mathbf{c}}(A x) \right\|_2^2 \ .
\end{equation}

MEBH is similar to the discrete-spectrum models used for beam-hardening correction in~\cite{vangompel2011bh,gu2013beam}, but uses a different parameterization and is estimated from a single-view pre-scan rather than a full scan, so it can be used to simulate projections for scan design.
Moreover, unlike polynomial fitted functions, which are not guaranteed to be concave and may behave unrealistically outside the fitted range, our function preserves the expected concave shape of the beam-hardening curve, so it extrapolates more reliably and remains physically meaningful over a range of path lengths.
A derivation of this model from the polychromatic attenuation model, along with a proof of concavity, is provided in the supplementary material.

Once $h_{\mathbf{c}^\ast}(\cdot)$ is fitted, EVCL generates a projection measurement at view $\phi_k$ as
\begin{equation}
\label{eq:BHfittedforward}
Y_k = h_{\mathbf{c}^\ast}(A_{\phi_k}x) + W_k, \qquad W_k \sim \mathcal{N}(0,\Lambda_k).
\end{equation}
Here, the noise follows the model in~\cite{Sauer1993}: $\Lambda_k$ is a diagonal matrix with entries $[\Lambda_k]_{(s,s)} = \exp([A_{\phi_k}x]_s)/\lambda_0$, where $\lambda_0$ is the blank-scan photon count and $[A_{\phi_k}x]_s$ is the projection value at index $s$.
Thus, the noise is independent across projection indices, and its standard deviation grows with the path length through the material.

\section{Joint View and Pose Optimization}
\label{sec:JointOptimization}

In this section, we describe how EVCL is used to jointly determine the optimal pose of the scanned object and the optimal subset of views.
The optimization assumes a fixed scanner geometry and rotation axis, so the cone-beam CT parameters, such as the source-to-axis distance and the detector geometry, are treated as known constants.

Let $x_{CAD}$ denote the voxelized CAD model.
We determine the optimal object pose and the optimal subset of views by solving
\begin{equation}
\label{eq:EVCLorientation}
(R^*,\Omega_K^*) = \argmin_{R,\,\Omega_K} EVCL(\Omega_K,Rx_{CAD}),
\end{equation}
where $R$ denotes the rotation matrix applied to $x_{CAD}$, $\Omega_K$ denotes a subset of $K$ view angles $\theta$ about the rotation axis, and $EVCL(\Omega_K,Rx_{CAD})$ denotes the EVCL of \eqref{eq:EVCL} computed with the reference object $x=Rx_{CAD}$.
Here, $K$ is a user-specified parameter that specifies the number of views considered in the pose optimization.

We solve \eqref{eq:EVCLorientation} using the double minimization
\begin{align}
R^* &= \argmin_{R} \ \min_{\Omega_K} EVCL(\Omega_K,Rx_{CAD}), \label{eq:EVCLouter}%
\end{align}
and set $\Omega_K^* = \argmin_{\Omega_K} EVCL(\Omega_K,R^*x_{CAD})$. For each candidate pose $R$ in \eqref{eq:EVCLouter}, the inner minimization over $\Omega_K$ identifies the optimal subset of $K$ view angles that minimizes the EVCL for the rotated CAD object $Rx_{CAD}$.
The minimized EVCL value is then used in the outer minimization to compare different object poses.
This double minimization is important because the quality of a pose should be assessed using its own optimal view subset.
This formulation is also computationally efficient, because the optimal view subset and its EVCL value can be obtained efficiently for each candidate pose, as explained in~\cite{vcl}.
Thus, the pose search does not require repeated evaluation of more expensive reconstruction-quality metrics.
In the following, we first describe the inner view selection and then the outer pose search.

\subsection{Inner Minimization: Sparse-View Selection}
\label{sec:ViewSelection}

For a given pose $R$, the inner minimization over $\Omega_K$ in \eqref{eq:EVCLouter} is solved with a procedure similar to the View Covariance Loss Selection (VCLS) algorithm described in Algorithms~1--3 of~\cite{vcl}.
Rather than exhaustively searching over all candidate subsets, this algorithm uses a randomized iterative coordinate-descent search to obtain an approximate minimizer.
The main difference from~\cite{vcl} is that the view-basis functions are generated using the noisy nonlinear forward model in \eqref{eq:projection_model}, so $R_{\Omega,m}$ and $\gamma_{\Omega,m}$ are computed over the full set of candidate views for each of the $M$ realizations, and each candidate subset is evaluated by averaging over the realizations as in \eqref{eq:EVCLapprox}.

\subsection{Outer Minimization: Pose Selection}
\label{sec:PoseSearch}

To solve the outer minimization in \eqref{eq:EVCLouter}, a parameterization of the object pose is required.
The pose matrix $R$ is parameterized as $R(\alpha,\beta) = R_y(\beta)R_x(\alpha)$, where
\begin{equation}
\label{eq:Rdef}
\setlength{\arraycolsep}{2.5pt}
R_x(\alpha) \!=\!
\begin{bmatrix}
1 & 0 & 0 \\
0 & \cos\alpha & -\sin\alpha \\
0 & \sin\alpha & \cos\alpha
\end{bmatrix}\!, \
R_y(\beta) \!=\!
\begin{bmatrix}
\cos\beta & 0 & \sin\beta \\
0 & 1 & 0 \\
-\sin\beta & 0 & \cos\beta
\end{bmatrix}\!.
\end{equation}

Although a general 3D pose requires rotations about three axes, it is sufficient to optimize only over rotations about the $x$- and $y$-axes.
This is because the scan already rotates the object about the scanner rotation axis ($z$-axis), so any initial rotation about the $z$-axis can be absorbed into the scan angle $\theta$ (see the supplementary material).
Therefore, the pose optimization reduces to a two-parameter search over $(\alpha,\beta)$.

The pose is optimized by a multi-resolution coordinate-descent search that iteratively alternates between updating $\alpha$ and $\beta$.
Each candidate pose is scored by rotating the CAD object and computing the inner minimum in \eqref{eq:EVCLouter} with the procedure of \cref{sec:ViewSelection}.
The search first scans the full angular range with a coarse step size and then refines the pose locally around the current estimate with a decreasing step size; the pseudocode is given in the supplementary material.

\section{Concept of Operations}
\label{sec:ConOps}

In this section, we describe how EVCL is used in a practical CAD-guided scan-design workflow.
Our proposed algorithm uses the CAD model to guide the sparse-view cone-beam CT scanning strategy for additively manufactured parts, with the objective of determining a scanning plan that improves the quality of the final reconstruction.
As illustrated in \Cref{fig:ConOps}, the overall procedure consists of six sequential stages.

\begin{enumerate}
\item \textbf{Capture single-view pre-scan.}
The object is placed in the scanner at some arbitrary pose, and a single-view pre-scan is acquired.

\item \textbf{Estimate beam-hardening parameters.}
The single-view pre-scan is used to align the CAD model with the pose of the object in the scanner, and the beam-hardening parameters $\mathbf{c}$ are then estimated from this view by solving \eqref{eq:BHfit}.

\item \textbf{Determine optimal object pose.}
Using the beam-hardening parameters $\mathbf{c}$ and the CAD model, the optimal object pose is determined.

\item \textbf{Place object in scanner.}
The object is placed in the scanner at the optimal pose.

\item \textbf{Acquire optimal view subset.}
Using the oriented CAD model, compute the optimal set of sparse view angles, and acquire the projections at those view angles.

\item \textbf{Compute MBIR reconstruction.}
Compute the model-based iterative reconstruction (MBIR)~\cite{mbir1,mbir2,mbir3} from the acquired sparse views.
\end{enumerate}

The single-view CAD alignment used in step 2 is described in the supplementary material.
Steps 2, 3 and 5 form the core components of the proposed algorithm, as described in the previous sections.

\section{Experimental Results}
\label{sec:experiments}

In this section, we evaluate the proposed EVCL-based pose and view selection method using both simulated and measured cone-beam CT datasets.

\subsection{Simulated Data}
\label{sec:simulated_data}

\begin{figure}[t]
\centering
\includegraphics[width=0.9\columnwidth]{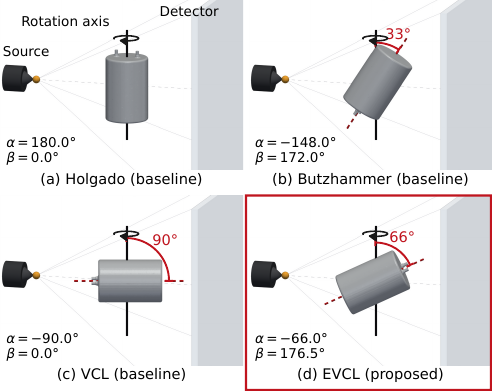}
\caption{
Comparison of object poses for the hip-can data, with the tilt angles $(\alpha,\beta)$ given in each panel.
}
\label{fig:OrientationSnapshots}
\end{figure}

\begin{figure}[t]
\centering
\includegraphics[width=0.95\columnwidth]{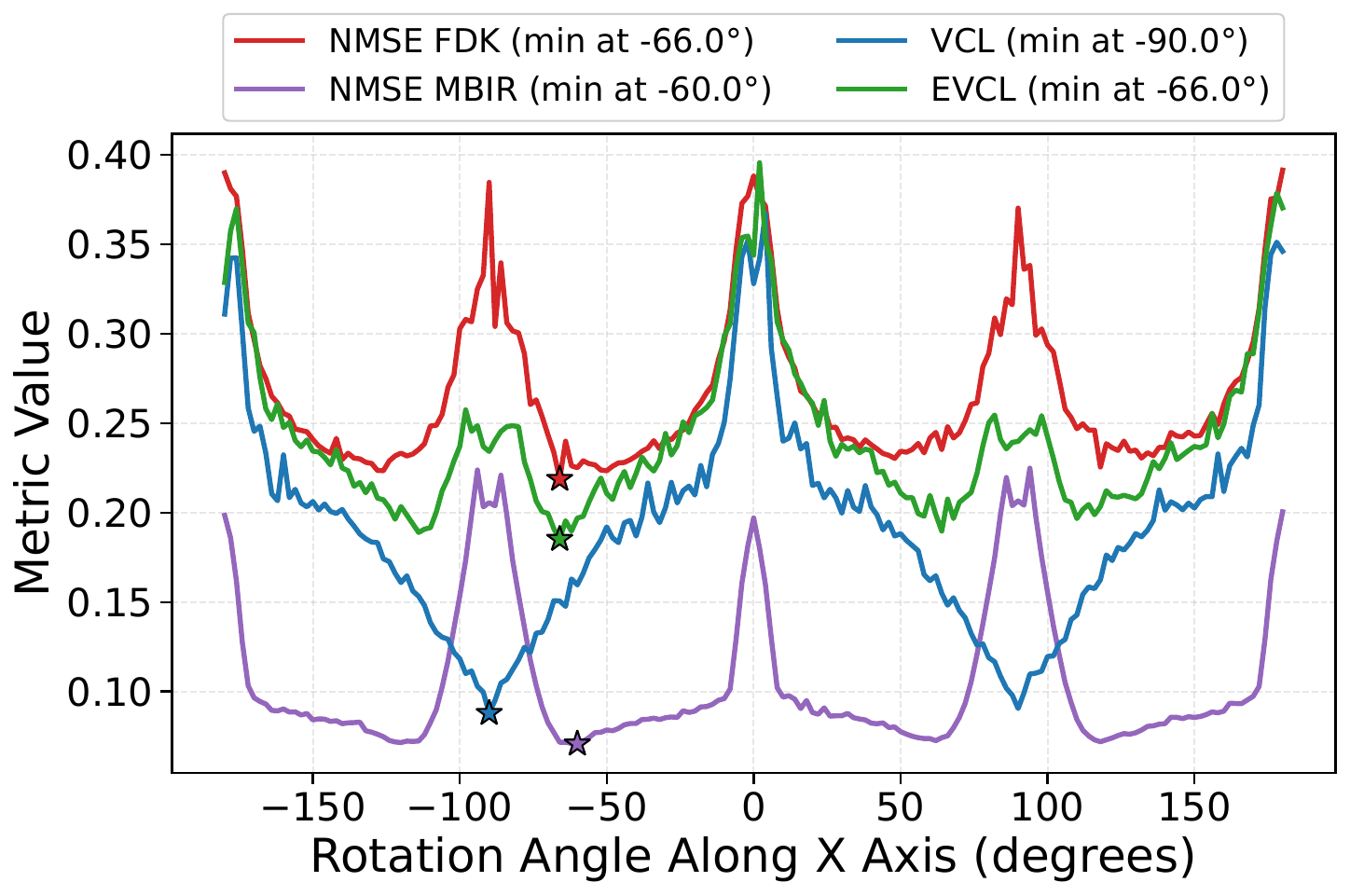}
\caption{
VCL, EVCL, and the NMSE reconstruction losses of FDK and MBIR as functions of the $x$-axis rotation angle $\alpha$, with the $y$-axis rotation angle $\beta$ fixed at $0^\circ$; stars mark the minimum of each curve.
EVCL follows the shape of the FDK loss, whereas the VCL minimum at $\alpha=-90^\circ$ coincides with a local maximum of both reconstruction losses.
}
\label{fig:VCLEVCLvsAlpha}
\end{figure}

\begin{figure*}[t]
\centering
\begin{minipage}[c]{0.6443\textwidth}
\centering
\includegraphics[width=\linewidth]{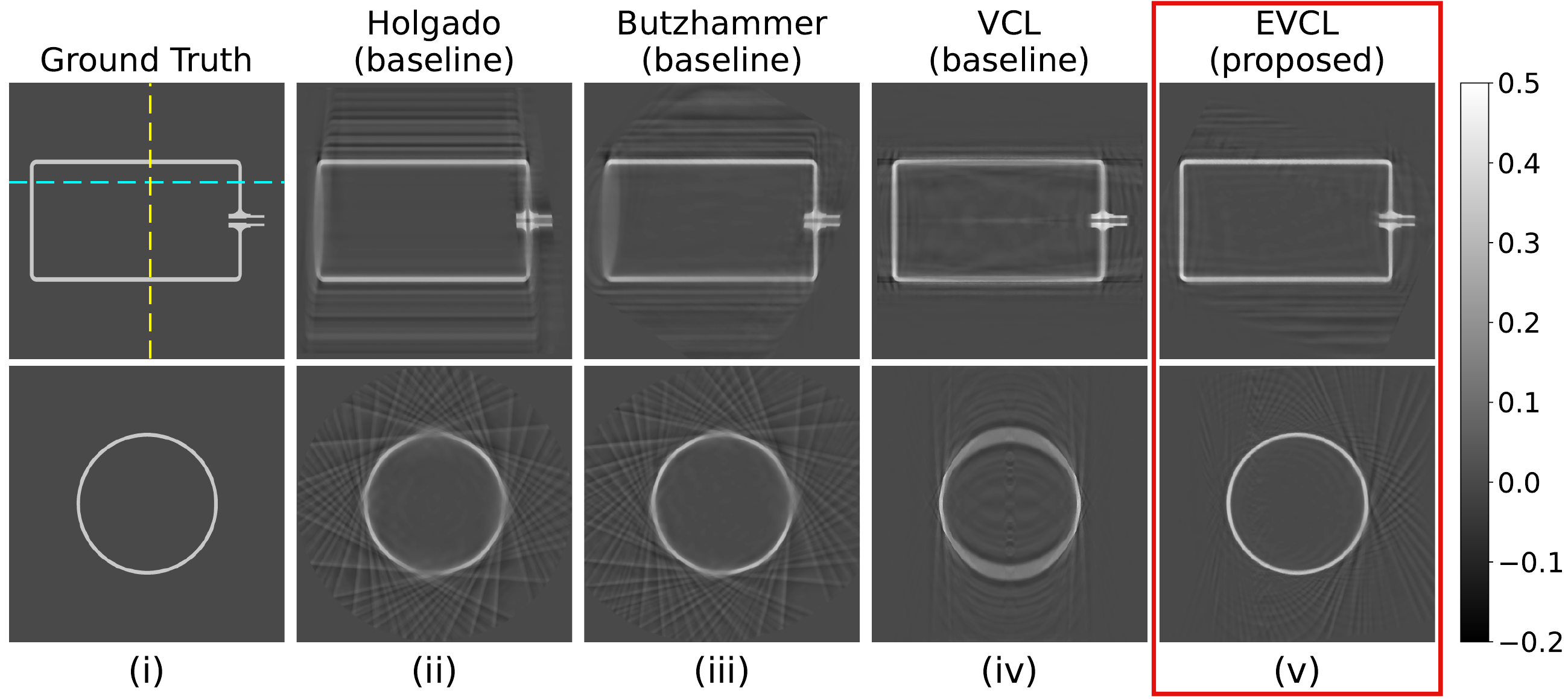}
\end{minipage}\hfill
\begin{minipage}[c]{0.34\textwidth}
\centering
\captionof{table}{Full width at half maximum (FWHM) and its error (Err.), both in mm, of the walls of the simulated hip-can data with 40 views, measured along the horizontal (cyan) and vertical (yellow) lines in the YZ slice of \cref{fig:HipCanReconComparison}(i).}
\label{table:FWHM}
\footnotesize
\setlength{\tabcolsep}{3pt}
\begin{tabular}{@{}lcccc@{}}
\toprule
& \multicolumn{2}{c}{Horizontal} & \multicolumn{2}{c}{Vertical} \\
\cmidrule(lr){2-3} \cmidrule(l){4-5}
Method & FWHM & Err. & FWHM & Err. \\
\midrule
Ground truth & 2.639 & -- & 3.016 & -- \\
Holgado & 4.147 & 1.508 & 3.393 & 0.377 \\
Butzhammer & 3.016 & 0.377 & 3.016 & \textbf{0.000} \\
VCL & 2.639 & \textbf{0.000} & 3.770 & 0.754 \\
EVCL (proposed) & 2.639 & \textbf{0.000} & 3.016 & \textbf{0.000} \\
\bottomrule
\end{tabular}
\end{minipage}
\caption{
Comparison of reconstructions of simulated hip-can data with 40 views using different scan-design strategies.
The top row shows a YZ slice, and the bottom row shows an XY slice.
(i) Ground truth, with the profile lines used in \cref{table:FWHM};
(ii)--(v) Holgado, Butzhammer, and VCL baselines and the proposed EVCL.
The EVCL scan-design strategy produces fewer artifacts and more accurate edges.
}
\label{fig:HipCanReconComparison}
\end{figure*}

In this subsection, we study the effect of object pose on a simulated hip-can dataset, using the CAD model as both the reference object and the ground truth.
The cone-beam data are simulated with a $488 \times 488$ detector with a $0.508$\,mm pixel pitch, a source-to-detector distance of $808.771$\,mm, a source-to-rotation-center distance of $600.059$\,mm, and a maximum source energy of $200$\,keV.
The data are reconstructed with MBIRTorch~\cite{mbirtorch} on a $488 \times 488 \times 488$ grid with a $0.377$\,mm voxel pitch.
EVCL is computed with $M=1$ realization, since using $M=3$ or $5$ gave poses with similar tilts and similar reconstruction quality, while the computation time grew almost linearly with $M$ (see the supplementary material).

We first compare EVCL with two baseline pose-selection methods and the original VCL method.
The first baseline is based on Holgado's method~\cite{opt_orient_path_length_3}, which uses path-length-related statistics to select the object pose.
This method favors poses that keep the path length relatively uniform during rotation, while also reducing the average path length, maximum path length, and imbalance between the maximum and minimum path lengths.
The second baseline is based on Butzhammer's methods~\cite{2020-ict-Butzhammer-Mueller-Hausotte, 2024-tm-Butzhammer-Hausotte-r5}, which favor poses and views that make the X-ray direction nearly perpendicular to the local surface normal for improved edge and surface sharpness, while penalizing views with excessive absorption caused by long path lengths.

\Cref{fig:OrientationSnapshots} shows the poses selected by the four methods.
\Cref{fig:VCLEVCLvsAlpha} plots VCL, EVCL, and the normalized mean squared error (NMSE) of the FDK and MBIR reconstructions versus $\alpha$, with $\beta=0^\circ$.
For each candidate pose, all four curves are computed with $80$ selected views.
Because VCL ignores beam hardening, it is minimized at $\alpha=-90.0^\circ$, a pose with relatively long X-ray path lengths through the material.
EVCL is instead minimized at $\alpha=-66.0^\circ$, a pose that better balances reducing beam hardening against preserving useful structural information; this minimum aligns with that of the FDK NMSE.
The MBIR NMSE is minimized at the nearby angle $\alpha=-60.0^\circ$, where the reconstruction quality is similar to that at $\alpha=-66.0^\circ$.
Thus, EVCL selects a near-optimal pose for MBIR without the much higher cost of running MBIR for every candidate pose.

\Cref{fig1:exp_results}(b) plots the peak signal-to-noise ratio (PSNR) and NMSE as functions of the number of views for the four scan-design strategies.
The EVCL-selected scan design achieves the best quality at every number of views: with $60$ views, it exceeds the PSNR of the best baseline with $200$ views, and at $100$ views it reduces the NMSE by $62\%$ relative to the best baseline.

\Cref{fig:HipCanReconComparison} shows the corresponding reconstructions using $40$ selected views.
The Holgado and Butzhammer baselines produce strong streak artifacts and blur the walls along the horizontal direction, while the VCL baseline distorts the top and bottom walls along the vertical direction.
In contrast, the EVCL-selected scan design produces sharper edges and fewer artifacts in both slices.
\Cref{table:FWHM} quantifies this with the full width at half maximum (FWHM) of the walls along a horizontal and a vertical line through the YZ slice with $40$ views.
Each baseline has a width error of at least $0.38$\,mm in at least one direction, whereas the EVCL-selected scan design matches the ground-truth widths in both directions.

\subsection{Real Experimental Data}
\label{sec:measured_data}

\begin{figure}[t]
\centering
\includegraphics[width=1.0\columnwidth]{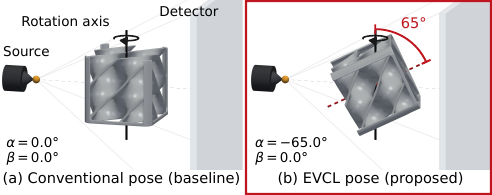}
\caption{
Poses of the heat exchanger for the measured data. The build axis (red dashed line in (b)) is aligned with the rotation axis in the conventional pose and tilted by $65^\circ$ in the EVCL pose.
}
\label{fig:MeasuredPose}
\end{figure}

\begin{figure*}[t]
\centering
\begin{minipage}[b]{0.48\textwidth}
\centering
\includegraphics[width=1.0\linewidth]{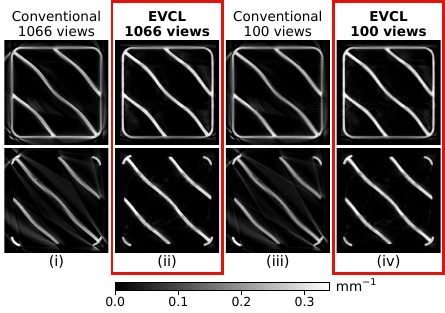}\\[1pt]
{\small (a) MBIR reconstructions}
\end{minipage}\hfill
\begin{minipage}[b]{0.50\textwidth}
\centering
\includegraphics[width=1.0\linewidth]{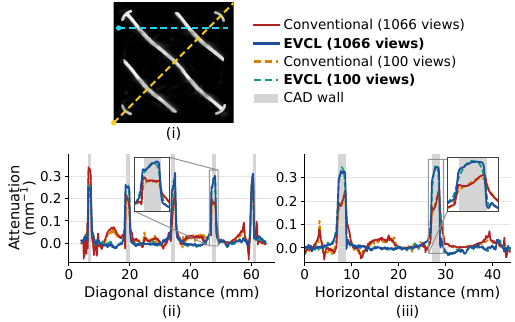}\\[1pt]
{\small (b) Line profiles}
\end{minipage}
\caption{
Comparison of MBIR reconstructions of the measured heat-exchanger data.
(a)~Two slices perpendicular to the build axis (top and bottom rows):
(i)~conventional and (ii)~EVCL pose with all $1066$ views;
(iii)~conventional pose with $100$ uniformly spaced views;
(iv)~EVCL pose with $100$ EVCL-selected views.
(b)~(i)~Bottom-row slice of (a) with the diagonal (yellow) and horizontal (cyan) profile lines;
(ii)~diagonal and (iii)~horizontal line profiles, with gray bands marking the walls of the registered CAD model and insets enlarging one wall.
With both dense and sparse views, the EVCL pose yields far fewer streak artifacts, clearer edges, and brighter gyroid walls than the conventional pose.
}
\label{fig:MeasuredRecon}
\end{figure*}

\begin{figure*}[t]
\centering
\begin{minipage}[b]{0.5\textwidth}
\centering
\includegraphics[width=1.0\linewidth]{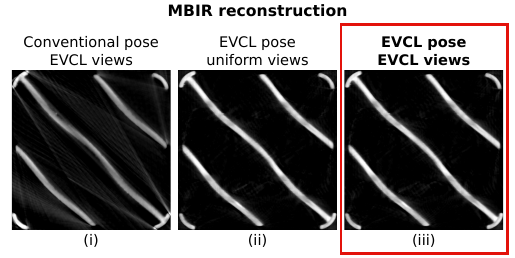}\\[1pt]
{\small (a) Pose and view ablation}
\end{minipage}\hfill
\begin{minipage}[b]{0.4\textwidth}
\centering
\includegraphics[width=1.0\linewidth]{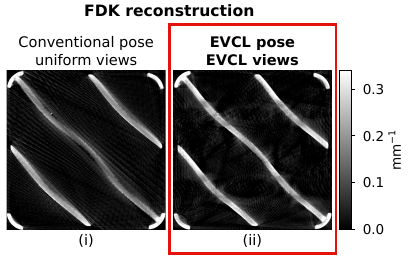}\\[1pt]
{\small (b) FDK reconstruction}
\end{minipage}
\caption{
Ablation on the measured heat-exchanger data with 100 views.
(a)~Pose versus views: (i) conventional pose with EVCL-selected views (views only); (ii) EVCL pose with uniformly spaced views (pose only); (iii) EVCL pose with EVCL-selected views (proposed).
(b)~Analytic reconstruction: (i) conventional scan (conventional pose, uniformly spaced views); (ii) proposed scan (EVCL pose, EVCL-selected views).
}
\label{fig:Ablation}
\end{figure*}

In this subsection, we evaluate the proposed scan design on measured cone-beam CT data of an additively manufactured 316H stainless-steel heat exchanger (\Cref{fig:MeasuredPose}).
The part measures $42\times42\times40$\,mm and consists of gyroid walls about $1.3$\,mm thick inside a thin frame with four corner posts.
The data were acquired on a ZEISS Metrotom~800 with a $1840 \times 1456$ detector with a $0.127$\,mm pixel pitch, a source-to-detector distance of $803.9$\,mm, a source-to-rotation-center distance of $261.0$\,mm, and a $215$\,kV tube voltage with a $0.25$\,mm copper filter.
Each scan has $1066$ views over a $197^\circ$ short-scan range, and all reconstructions use a $0.041$\,mm voxel pitch.

With the given CAD model and pre-scan of this heat exchanger, we used the concept of operations in \cref{sec:ConOps} to jointly select the object pose and projection views. To simplify physical positioning by the CT operator, we fixed $\beta=0^\circ$ and searched only over $\alpha$ using a one-dimensional version of the pose search in \cref{sec:PoseSearch}. The search selected $\alpha^\ast=-65.0^\circ$ (\Cref{fig:MeasuredPose}b).

The part had previously been scanned in the conventional way, in a vertical pose chosen by the CT operator, and this scan serves as the baseline.
We then rescanned the same part in the EVCL-selected pose with the same acquisition settings; the realized tilt was within $1^\circ$ of the planned $-65^\circ$.
Because of limited access to the CT system, we did not rescan the part in the poses selected by the other baseline methods, and therefore compare the proposed scan only with the conventional scan.
Both datasets were corrected for beam hardening by applying the inverse of the MEBH function in \eqref{eq:BHfittedfunction} to the measured projections (see the supplementary material), and were then reconstructed with MBIRTorch~\cite{mbirtorch} using the same regularization parameters and number of iterations.
To compare the two poses in the same coordinate frame, both reconstructions were rigidly registered to the CAD model.

\Cref{fig:MeasuredRecon}a shows two slices perpendicular to the build axis, near the build-plate end (top row) and at mid-height (bottom row), and \Cref{fig:MeasuredRecon}b shows line profiles in the mid-height slice.
In the conventional pose, streaks extending from the corner posts and walls remain even with dense views and become denser with sparse views.
Notably, these streaks persist even after beam-hardening correction.
In contrast, the EVCL-selected pose largely removes them and gives clearer wall edges.
This is further confirmed by the line profiles, where the EVCL-selected pose yields higher values on the gyroid walls and reduced artifacts in the air.
Overall, the EVCL scan design improves the visibility of fine structural features and thereby enhances the inspectability of complex additively manufactured parts such as this heat exchanger.

\subsection{Ablation Study}
\label{sec:ablation}

\noindent\textbf{Pose versus views.}
To separate the contributions of the pose and the views, we reconstructed the measured data of \cref{sec:measured_data} with $100$ views while changing only one of them (\cref{fig:Ablation}a): (i) the conventional pose with EVCL-selected views and (ii) the EVCL pose with uniformly spaced views, compared with (iii) the proposed scan, which changes both.
Changing only the views still leaves strong streaks radiating from the corner posts and walls, whereas changing only the pose largely removes them and gives a reconstruction similar to the proposed scan.
Thus, for this part, most of the improvement comes from the pose, and view selection alone does not remove the artifacts of the conventional pose, which shows the importance of optimizing the pose and not only the view subset.

\noindent\textbf{Analytic reconstruction.}
To test whether the scan design also benefits analytic reconstruction, we reconstructed the conventional and the proposed scans with FDK~\cite{FDK} using Parker short-scan weights~\cite{parker1982} (\cref{fig:Ablation}b).
As expected with $100$ views, both FDK reconstructions are noisier than the MBIR reconstructions of the same scans.
Nevertheless, the proposed scan removes the long straight streaks of the conventional scan, leaving only a fine curved texture between the walls, and gives brighter and more uniform walls.
Hence, the EVCL scan design improves reconstruction quality across different reconstruction methods.

\section{Conclusion}
\label{sec:conclusion}

In this paper, we presented EVCL, a scan-design metric that is directly linked to the reconstruction error under a realistic model of the CT measurement process, and used it to jointly select the object pose and the sparse-view subset.
EVCL extends VCL by accounting for beam hardening and measurement noise, which is essential for pose selection, since VCL can favor a pose whose excessively long X-ray paths through the material lead to a high reconstruction error.
Based on EVCL, we formed a practical CT scan-design workflow that requires only the CAD model and a single-view pre-scan, although the method can be extended to other applications as long as a representative volume of the scanned object is available.
On measured data, the EVCL-selected pose substantially reduced the streak artifacts that persist in the conventional pose, even with dense views and with the standard FDK reconstruction used in routine inspection.
These results suggest that EVCL can be readily integrated into practical CT scanning pipelines to improve the inspection of complex manufactured parts.

\section*{Acknowledgments}
This research was co-authored by UT-Battelle, LLC under contract DE-AC05-00OR22725 with the US Department of Energy (DOE).
Research supported by an appointment to the Oak Ridge National Laboratory GRO Program and sponsored by the office of Critical Minerals and Energy Innovation (CMEI), Advanced Materials \& Manufacturing Technologies Office (AMMTO).
The US government retains and the publisher, by accepting the article for publication, acknowledges that the US government retains a nonexclusive, paid-up, irrevocable, worldwide license to publish or reproduce the published form of this manuscript, or allow others to do so, for US government purposes.
DOE will provide public access to these results of federally sponsored research in accordance with the DOE Public Access Plan (\url{http://energy.gov/downloads/doe-public-access-plan}).
C. Bouman was partially supported by the Showalter Trust.

{
    \small
    \bibliographystyle{fullnames}
    \bibliography{references}

\begin{thebibliography}{35}
\providecommand{\natexlab}[1]{#1}
\providecommand{\url}[1]{\texttt{#1}}
\expandafter\ifx\csname urlstyle\endcsname\relax
  \providecommand{\doi}[1]{doi: #1}\else
  \providecommand{\doi}{doi: \begingroup \urlstyle{rm}\Url}\fi

\bibitem[Bakker et~al.(2020)Bakker, van Hoof, and
  Welling]{bakker2020experimental}
Tim Bakker, Herke van Hoof, and Max Welling.
\newblock Experimental design for {MRI} by greedy policy search.
\newblock In \emph{Advances in Neural Information Processing Systems
  (NeurIPS)}, 2020.

\bibitem[Batenburg et~al.(2013)Batenburg, Palenstijn, Bal{\'a}zs, and
  Sijbers]{batenburg2013dynamic}
K.~Joost Batenburg, Willem~Jan Palenstijn, P{\'e}ter Bal{\'a}zs, and Jan
  Sijbers.
\newblock Dynamic angle selection in binary tomography.
\newblock \emph{Computer Vision and Image Understanding}, 117\penalty0
  (4):\penalty0 306--318, 2013.

\bibitem[Bauer et~al.(2022)Bauer, Forndran, Schromm, and Grosse]{LR2}
Fabian Bauer, Daniel Forndran, Thomas Schromm, and Christian~U. Grosse.
\newblock Practical part-specific trajectory optimization for robot-guided
  inspection via computed tomography.
\newblock \emph{Journal of Nondestructive Evaluation}, 41\penalty0
  (3):\penalty0 55, 2022.

\bibitem[Brierley and {Wei\ss}(2026)]{opt_orient_path_length_1}
Nick Brierley and Moritz {Wei\ss}.
\newblock Algorithmic {CT}-scan geometry optimisation and fixtures from sample
  {CAD} models.
\newblock In \emph{15th Conference on Industrial Computed Tomography (iCT
  2026)}, 2026.

\bibitem[Butzhammer and Hausotte(2024)]{2024-tm-Butzhammer-Hausotte-r5}
Lorenz Butzhammer and Tino Hausotte.
\newblock Task-specific scan trajectory modification for dimensional {X}-ray
  computed tomography with high throughput.
\newblock \emph{tm -- Technisches Messen}, 91\penalty0 (S1):\penalty0 S2--S7,
  2024.

\bibitem[Butzhammer et~al.(2020)Butzhammer, M{\"u}ller, and
  Hausotte]{2020-ict-Butzhammer-Mueller-Hausotte}
Lorenz Butzhammer, Andreas~Michael M{\"u}ller, and Tino Hausotte.
\newblock Comparison of geometrically derived quality criteria regarding
  optimal workpiece orientation for computed tomography measurements.
\newblock In \emph{10th Conference on Industrial Computed Tomography (iCT
  2020)}, 2020.

\bibitem[Buzzard et~al.(2026)Buzzard, Bouman, Lin, and Li]{mbirtorch}
Gregery~T. Buzzard, Charles~A. Bouman, Jingsong Lin, and Ziyun Li.
\newblock {MBIRTorch}: {H}igh-performance tomographic reconstruction using
  {PyTorch}.
\newblock Software library, 2026.

\bibitem[Dabravolski et~al.(2014)Dabravolski, Batenburg, and
  Sijbers]{dabravolski2014dynamic}
Andrei Dabravolski, Kees~Joost Batenburg, and Jan Sijbers.
\newblock Dynamic angle selection in {X}-ray computed tomography.
\newblock \emph{Nuclear Instruments and Methods in Physics Research Section B:
  Beam Interactions with Materials and Atoms}, 324:\penalty0 17--24, 2014.

\bibitem[du~Plessis and Waller(2018)]{iCT_time}
Anton du Plessis and Jess~M. Waller.
\newblock Simple and standardised {X}-ray {CT} testing in metal additive
  manufacturing.
\newblock \emph{Metal Additive Manufacturing}, 4\penalty0 (4), 2018.

\bibitem[Feldkamp et~al.(1984)Feldkamp, Davis, and Kress]{FDK}
Lee~A. Feldkamp, Lloyd~C. Davis, and James~W. Kress.
\newblock Practical cone-beam algorithm.
\newblock \emph{Journal of the Optical Society of America A}, 1\penalty0
  (6):\penalty0 612--619, 1984.

\bibitem[Fischer et~al.(2016)Fischer, Lasser, Schrapp, Stephan, and
  No{\"e}l]{fischer2016object}
Andreas Fischer, Tobias Lasser, Michael Schrapp, J{\"u}rgen Stephan, and
  Peter~B. No{\"e}l.
\newblock Object specific trajectory optimization for industrial {X}-ray
  computed tomography.
\newblock \emph{Scientific Reports}, 6:\penalty0 19135, 2016.

\bibitem[Gu and Dogand{\v{z}}i{\'c}(2013)]{gu2013beam}
Renliang Gu and Aleksandar Dogand{\v{z}}i{\'c}.
\newblock Beam hardening correction via mass attenuation discretization.
\newblock In \emph{IEEE International Conference on Acoustics, Speech and
  Signal Processing (ICASSP)}, pages 1085--1089, 2013.

\bibitem[Helin et~al.(2022)Helin, Hyv{\"o}nen, and Puska]{helin2022edge}
Tapio Helin, Nuutti Hyv{\"o}nen, and Juha-Pekka Puska.
\newblock Edge-promoting adaptive {Bayesian} experimental design for {X}-ray
  imaging.
\newblock \emph{SIAM Journal on Scientific Computing}, 44\penalty0
  (3):\penalty0 B506--B530, 2022.

\bibitem[Holgado et~al.(2023)Holgado, Ortega, Plaza, Yag{\"u}e-Fabra, and
  Villarraga-G{\'o}mez]{opt_orient_path_length_3}
Ibon Holgado, Naiara Ortega, Soraya Plaza, Jos{\'e}~A. Yag{\"u}e-Fabra, and
  Herminso Villarraga-G{\'o}mez.
\newblock Estimation of optimal sample orientation for accurate industrial
  computed tomography scanning.
\newblock In \emph{euspen's 23rd International Conference and Exhibition},
  pages 415--418, 2023.

\bibitem[Ito et~al.(2020)Ito, Ohtake, and Suzuki]{opt_orient_path_length_4}
Toshimasa Ito, Yutaka Ohtake, and Hiromasa Suzuki.
\newblock Orientation optimization and making jigs for {X}-ray {CT} scanning.
\newblock In \emph{10th Conference on Industrial Computed Tomography (iCT
  2020)}, 2020.

\bibitem[Jiang et~al.(2024)Jiang, Lei, and Daniilidis]{jiang2024fisherrf}
Wen Jiang, Boshu Lei, and Kostas Daniilidis.
\newblock {FisherRF}: Active view selection and mapping with radiance fields
  using {Fisher} information.
\newblock In \emph{European Conference on Computer Vision (ECCV)}, pages
  422--440, 2024.

\bibitem[Kaufmann et~al.(2020)Kaufmann, Effenberger, Tsoulos, Frommknecht,
  Unholzer, Junior, and Hoschke]{opt_orient_path_length_2}
Manuel Kaufmann, Ira Effenberger, Anton Tsoulos, Andreas Frommknecht, Theresa
  Unholzer, Volker Junior, and Klaus Hoschke.
\newblock Specimen orientation optimization and automated fixture generation
  for computed tomography.
\newblock In \emph{12th International Symposium on NDT in Aerospace}, 2020.

\bibitem[Kisner et~al.(2012)Kisner, Haneda, Bouman, Skatter, Kourinny, and
  Bedford]{mbir3}
Sherman~J. Kisner, Eri Haneda, Charles~A. Bouman, Sondre Skatter, Mikhail
  Kourinny, and Simon Bedford.
\newblock Model-based {CT} reconstruction from sparse views.
\newblock In \emph{Second International Conference on Image Formation in X-Ray
  Computed Tomography}, pages 444--447, 2012.

\bibitem[Lin et~al.(2025)Lin, Venkatakrishnan, Rahman, Buzzard, Ziabari, and
  Bouman]{epvs}
Jingsong Lin, Singanallur~V. Venkatakrishnan, Obaidullah Rahman, Gregery~T.
  Buzzard, Amirkoushyar Ziabari, and Charles~A. Bouman.
\newblock An adaptive view selection algorithm for large-scale cone-beam {CT}
  reconstruction.
\newblock In \emph{14th Conference on Industrial Computed Tomography (iCT
  2025)}, 2025.

\bibitem[Lin et~al.(2026)Lin, Ziabari, Venkatakrishnan, Rahman, Buzzard, and
  Bouman]{vcl}
Jingsong Lin, Amirkoushyar Ziabari, Singanallur~V. Venkatakrishnan, Obaidullah
  Rahman, Gregery~T. Buzzard, and Charles~A. Bouman.
\newblock Tomographic sparse view selection using the view covariance loss.
\newblock \emph{IEEE Transactions on Pattern Analysis and Machine
  Intelligence}, 48\penalty0 (10):\penalty0 11335--11345, 2026.

\bibitem[Linde et~al.(2025)Linde, Wiest, Trauth, and
  Sause]{opt_orient_robot_ct_1}
Maximilian Linde, Wolfram Wiest, Anna Trauth, and Markus G.~R. Sause.
\newblock Trajectory optimization for few-view robot-based {CT}: Transitioning
  from static to object-specific acquisition geometries.
\newblock \emph{Tomography of Materials and Structures}, 7:\penalty0 100058,
  2025.

\bibitem[{{Linde}} et~al.(2025){{Linde}}, Wiest, Trauth, and
  Sause]{opt_orient_robot_ct_2}
Maximilian {{Linde}}, Wolfram Wiest, Anna Trauth, and Markus G.~R. Sause.
\newblock Automated robot-based computed tomography trajectory optimization
  using differential evolution in {3D} {Radon} space.
\newblock \emph{Journal of Nondestructive Evaluation}, 44\penalty0
  (3):\penalty0 71, 2025.

\bibitem[Matz et~al.(2022)Matz, Holub, and Schielein]{matz2022trajectory}
Annabel Matz, Wolfgang Holub, and Richard Schielein.
\newblock Trajectory optimization in computed tomography based on object
  geometry.
\newblock In \emph{11th Conference on Industrial Computed Tomography (iCT
  2022)}, 2022.

\bibitem[Meyer et~al.(2026)Meyer, Ziabari, Spencer, Hassen, and
  Ramuhalli]{meyer2026nde}
Ryan Meyer, Amir~Koushyar Ziabari, Ryan Spencer, Ahmed Hassen, and Pradeep
  Ramuhalli.
\newblock 2026 {NDE} for advanced manufacturing workshop report.
\newblock Technical Report ORNL/LTR-2026/4735, Oak Ridge National Laboratory,
  2026.

\bibitem[Pan et~al.(2022)Pan, Lai, Song, and Huang]{pan2022activenerf}
Xuran Pan, Zihang Lai, Shiji Song, and Gao Huang.
\newblock {ActiveNeRF}: Learning where to see with uncertainty estimation.
\newblock In \emph{European Conference on Computer Vision (ECCV)}, pages
  230--246, 2022.

\bibitem[Parker(1982)]{parker1982}
Dennis~L. Parker.
\newblock Optimal short scan convolution reconstruction for fan beam {CT}.
\newblock \emph{Medical Physics}, 9\penalty0 (2):\penalty0 254--257, 1982.

\bibitem[Sauer and Bouman(1993)]{Sauer1993}
Ken~D. Sauer and Charles~A. Bouman.
\newblock A local update strategy for iterative reconstruction from
  projections.
\newblock \emph{IEEE Transactions on Signal Processing}, 41\penalty0
  (2):\penalty0 534--548, 1993.

\bibitem[Shen et~al.(2022)Shen, Wang, Wu, Yang, and Dong]{shen2022learning}
Ziju Shen, Yufei Wang, Dufan Wu, Xu Yang, and Bin Dong.
\newblock Learning to scan: A deep reinforcement learning approach for
  personalized scanning in {CT} imaging.
\newblock \emph{Inverse Problems and Imaging}, 16\penalty0 (1):\penalty0
  179--195, 2022.

\bibitem[Thibault et~al.(2007)Thibault, Sauer, Bouman, and Hsieh]{mbir1}
Jean-Baptiste Thibault, Ken~D. Sauer, Charles~A. Bouman, and Jiang Hsieh.
\newblock A three-dimensional statistical approach to improved image quality
  for multislice helical {CT}.
\newblock \emph{Medical Physics}, 34\penalty0 (11):\penalty0 4526--4544, 2007.

\bibitem[Thompson et~al.(2016)Thompson, Maskery, and Leach]{iCT_review}
Adam Thompson, Ian Maskery, and Richard~K. Leach.
\newblock {X}-ray computed tomography for additive manufacturing: a review.
\newblock \emph{Measurement Science and Technology}, 27\penalty0 (7):\penalty0
  072001, 2016.

\bibitem[Van~Gompel et~al.(2011)Van~Gompel, Van~Slambrouck, Defrise, Batenburg,
  de~Mey, Sijbers, and Nuyts]{vangompel2011bh}
Gert Van~Gompel, Katrien Van~Slambrouck, Michel Defrise, K.~Joost Batenburg,
  Johan de Mey, Jan Sijbers, and Johan Nuyts.
\newblock Iterative correction of beam hardening artifacts in {CT}.
\newblock \emph{Medical Physics}, 38\penalty0 (S1):\penalty0 S36--S49, 2011.

\bibitem[Wang et~al.(2023)Wang, Shang, Zhang, Zhao, Liang, and
  Zhou]{wang2023active}
Ce Wang, Kun Shang, Haimiao Zhang, Shang Zhao, Dong Liang, and S.~Kevin Zhou.
\newblock Active {CT} reconstruction with a learned sampling policy.
\newblock In \emph{ACM International Conference on Multimedia (ACM MM)}, pages
  7226--7235, 2023.

\bibitem[Wu et~al.(2026)Wu, Zha, Cao, Li, Cai, and Liu]{wu2026pge}
Yulun Wu, Ruyi Zha, Wei Cao, Yingying Li, Yuanhao Cai, and Yaoyao Liu.
\newblock Active view selection with perturbed {Gaussian} ensemble for
  tomographic reconstruction.
\newblock In \emph{European Conference on Computer Vision (ECCV)}, pages
  405--424, 2026.

\bibitem[Yu et~al.(2011)Yu, Thibault, Bouman, Sauer, and Hsieh]{mbir2}
Zhou Yu, Jean-Baptiste Thibault, Charles~A. Bouman, Ken~D. Sauer, and Jiang
  Hsieh.
\newblock Fast model-based {X}-ray {CT} reconstruction using spatially
  nonhomogeneous {ICD} optimization.
\newblock \emph{IEEE Transactions on Image Processing}, 20\penalty0
  (1):\penalty0 161--175, 2011.

\bibitem[Zhang et~al.(2019)Zhang, Romero, Muckley, Vincent, Yang, and
  Drozdzal]{zhang2019reducing}
Zizhao Zhang, Adriana Romero, Matthew~J. Muckley, Pascal Vincent, Lin Yang, and
  Michal Drozdzal.
\newblock Reducing uncertainty in undersampled {MRI} reconstruction with active
  acquisition.
\newblock In \emph{Proceedings of the IEEE/CVF Conference on Computer Vision
  and Pattern Recognition (CVPR)}, 2019.

\end{thebibliography}


\begin{thebibliography}{4}
\providecommand{\natexlab}[1]{#1}
\providecommand{\url}[1]{\texttt{#1}}
\expandafter\ifx\csname urlstyle\endcsname\relax
  \providecommand{\doi}[1]{doi: #1}\else
  \providecommand{\doi}{doi: \begingroup \urlstyle{rm}\Url}\fi

\bibitem[Gu and Dogand{\v{z}}i{\'c}(2013)]{gu2013beam}
Renliang Gu and Aleksandar Dogand{\v{z}}i{\'c}.
\newblock Beam hardening correction via mass attenuation discretization.
\newblock In \emph{IEEE International Conference on Acoustics, Speech and
  Signal Processing (ICASSP)}, pages 1085--1089, 2013.

\bibitem[Herrera et~al.(1998)Herrera, Lozano, and Verdegay]{herrera1998rcga}
Francisco Herrera, Manuel Lozano, and Jos{\'e}~Luis Verdegay.
\newblock Tackling real-coded genetic algorithms: Operators and tools for
  behavioural analysis.
\newblock \emph{Artificial Intelligence Review}, 12\penalty0 (4):\penalty0
  265--319, 1998.

\bibitem[Lin et~al.(2026)Lin, Ziabari, Venkatakrishnan, Rahman, Buzzard, and
  Bouman]{vcl}
Jingsong Lin, Amirkoushyar Ziabari, Singanallur~V. Venkatakrishnan, Obaidullah
  Rahman, Gregery~T. Buzzard, and Charles~A. Bouman.
\newblock Tomographic sparse view selection using the view covariance loss.
\newblock \emph{IEEE Transactions on Pattern Analysis and Machine
  Intelligence}, 48\penalty0 (10):\penalty0 11335--11345, 2026.

\bibitem[Van~Gompel et~al.(2011)Van~Gompel, Van~Slambrouck, Defrise, Batenburg,
  de~Mey, Sijbers, and Nuyts]{vangompel2011bh}
Gert Van~Gompel, Katrien Van~Slambrouck, Michel Defrise, K.~Joost Batenburg,
  Johan de Mey, Jan Sijbers, and Johan Nuyts.
\newblock Iterative correction of beam hardening artifacts in {CT}.
\newblock \emph{Medical Physics}, 38\penalty0 (S1):\penalty0 S36--S49, 2011.

\end{thebibliography}
}

\end{document}


\maketitlesupplementary

The following contains supplementary material for the main paper.
\Cref{sec:EVCLProof} proves Theorem~1 of the main paper.
\Cref{sec:BHFunction} derives the multi-exponential beam-hardening (MEBH) function, proves its concavity, and describes how it is used to correct the measured data.
\Cref{sec:PoseSearch} explains why the pose search only needs to consider rotations about the $x$- and $y$-axes and gives the pseudocode of the search, and \cref{sec:SingleViewAlignment} describes the single-view CAD alignment.
Finally, \cref{sec:NumRealizations} studies the effect of the number of realizations used to approximate EVCL.

\section{Proof of Theorem 1}
\label{sec:EVCLProof}

This section provides the proof of Theorem~1 in the main paper.
The theorem shows that the Expected View Covariance Loss (EVCL) is equal to the expected normalized mean squared error (ENMSE) associated with the least-squares estimate $\hat{X}_{\Omega,w^*} = T_{\Omega}w^*$ of the reference object, where $w^* = (T_{\Omega}^tT_{\Omega})^{-1}T_{\Omega}^tx$.
More specifically, under the assumptions that $\|x\|^2>0$ and that $T_{\Omega}^tT_{\Omega}$ is invertible with probability $1$, Theorem~1 states that
\begin{equation}
\label{eq:EVCLNMSE_supp}
EVCL(\Omega) = \dfrac{\mathbb{E}\!\left[\|x-\hat{X}_{\Omega,w^*}\|^2\right]}{\|x\|^2},
\end{equation}
where $EVCL(\Omega) = 1 - \mathbb{E}\!\left[\gamma_\Omega^t R_\Omega^{-1}\gamma_\Omega\right]$, $R_{\Omega} = T_{\Omega}^t T_{\Omega}$, and $\gamma_{\Omega} = T_{\Omega}^t x/\|x\|$.

\noindent\textit{Proof:}
For a fixed realization of $T_{\Omega}$, the result in~\cite{vcl} shows that the corresponding VCL is equal to the NMSE reconstruction loss.
That is,
\begin{equation}
1-\gamma_{\Omega}^tR_{\Omega}^{-1}\gamma_{\Omega}
=
\frac{\|x-\hat{X}_{\Omega,w^*}\|^2}{\|x\|^2}.
\end{equation}
Since this equality holds for every realization of $T_{\Omega}$ for which $R_{\Omega}$ is invertible, which occurs with probability $1$, taking the expectation of both sides with respect to the randomness in $T_{\Omega}$ gives
\begin{align}
EVCL(\Omega)
&= 1-\mathbb{E}\!\left[\gamma_{\Omega}^tR_{\Omega}^{-1}\gamma_{\Omega}\right] \\
&= \frac{\mathbb{E}\!\left[\|x-\hat{X}_{\Omega,w^*}\|^2\right]}{\|x\|^2}.
\end{align}
This proves \eqref{eq:EVCLNMSE_supp}.
\hfill $\square$

\section{The Multi-Exponential Beam-Hardening Function}
\label{sec:BHFunction}

This section provides the details of the MEBH function $h_{\mathbf{c}}$ in Sec.~3.2 of the main paper.
\Cref{sec:MEBHDerivation} derives $h_{\mathbf{c}}$ from a polychromatic X-ray attenuation model, \cref{sec:BHFunctionConcavity} proves that it is concave, and \cref{sec:BHCorrectionMeasured} describes how it is inverted to correct the measured data in Sec.~6.2 of the main paper.

\subsection{Derivation of the MEBH Function}
\label{sec:MEBHDerivation}

\noindent\textbf{Polychromatic attenuation model.}
In this paper, we consider only the case of a scanned object consisting of a single material.
In this case, the attenuation at position $s$ and energy $E$ has the separable form $x(s)\mu(E)$, so that the attenuated intensity can be modeled as
\begin{align}
\label{eq:attintensity}
I
&= \int_0^\infty I_0(E)\exp\!\left\{- \mu(E) \int_0^S x(s)\,ds\right\}dE \ ,
\end{align}
where $x(s)\in [0,1]$ is the volume fraction for the material at location $s$, $\mu(E)$ is the attenuation function of the material, and $I_0(E)$ denotes the effective X-ray flux at energy $E$.
Define the path length through the material as $p = \int_0^S x(s)\,ds$, the blank-scan intensity as $I_0=\int_0^\infty I_0(E)\,dE$, and the normalized effective X-ray spectrum as
\begin{equation}
\bar{I}_0(E)=\frac{I_0(E)}{\int_0^\infty I_0(E)\,dE}.
\end{equation}
Then the beam-hardening function, defined as the negative log intensity ratio, is
\begin{align}
h(p)
&\triangleq -\log\!\left(\frac{I}{I_0}\right) \nonumber \\
&= -\log\!\left(\int_0^\infty \bar{I}_0(E)\exp\!\left(-\mu(E)p\right)\,dE\right).
\label{eq:BHCurveEnergy}
\end{align}
A single view with beam hardening can be simulated as $y_{\mathrm{sim}} = h\left( A x \right)$, where $A$ is the discretized projection operator and $x$ is the discretized volume fraction.
However, evaluating $h$ requires the effective X-ray flux $I_0(E)$, which is typically not known.
Therefore, we approximate $h$ with the MEBH function, a low-dimensional parametric function whose parameters can be estimated directly from measured projection data.
Since the MEBH function is derived from \eqref{eq:BHCurveEnergy} below, it remains connected to the underlying physics rather than serving as a purely empirical fitting model.

\noindent\textbf{Change of variables.}
We first re-parameterize \eqref{eq:BHCurveEnergy} in terms of the attenuation coefficient $\mu$, similar to Gu and Dogand\v{z}i\'{c}~\cite{gu2013beam}.
To do this, we assume that $\mu(E)$ is strictly decreasing over the energy range of the source (i.e., the material has no absorption edge in this range), so that it has an inverse, denoted by $E(\mu)$.
Then define
\begin{equation}
\tilde{I}_0(\mu)=\bar{I}_0(E(\mu))\left|\frac{dE}{d\mu}\right|,
\end{equation}
so that
\begin{equation}
h(p)=-\log\!\left(\int_{\mu_{\min}}^{\mu_{\max}} \tilde{I}_0(\mu)\exp(-\mu p)\,d\mu\right),
\label{eq:BHCurveMu}
\end{equation}
where $\mu_{\min}$ and $\mu_{\max}$ denote the minimum and maximum attenuation coefficients over the relevant energy range.

\noindent\textbf{Piecewise-constant approximation.}
The MEBH function is obtained by approximating the attenuation coefficient variable $\mu$ using a piecewise-constant model over the attenuation domain.
In particular, cover the interval $[\mu_{\min},\mu_{\max}]$ with $N$ components of width $c_0$ centered at $c_0, 2c_0, \ldots, Nc_0$, so that $Nc_0 \geq \mu_{\max}$, and approximate $\mu$ in the $i$th component by the representative value $i c_0$, for $i=1,\ldots,N$.
Then the spectral weight of the $i$th component can be absorbed into a coefficient $c_i$, so that
\begin{equation}
\int_{\mu_{\min}}^{\mu_{\max}} \tilde{I}_0(\mu)\exp(-\mu p)\,d\mu
\approx
\sum_{i=1}^{N} \exp\!\left(-i c_0 p - c_i\right).
\end{equation}
Components that lie outside $[\mu_{\min},\mu_{\max}]$ receive negligible spectral weight, which corresponds to a large value of $c_i$.
Substituting this approximation into \eqref{eq:BHCurveMu} yields the MEBH function
\begin{equation}
h_{\mathbf{c}}(p) = -\log\!\left(\sum_{i=1}^{N} \exp\!\left(-i c_0 p - c_i\right)\right),
\label{eq:BHfittedfunction}
\end{equation}
where $\mathbf{c}=[c_0,c_1,\ldots,c_N]^t$ is the parameter vector.
Thus, $h_{\mathbf{c}}$ is a low-dimensional approximation to $h$ in \eqref{eq:BHCurveMu}: it represents the polychromatic transmission $I/I_0$ by a weighted sum of $N$ exponentials with attenuation coefficients $c_0, 2c_0, \ldots, Nc_0$.
Similar discrete-spectrum models were used for beam-hardening correction by Van Gompel \emph{et~al.}~\cite{vangompel2011bh} and by Gu and Dogand\v{z}i\'{c}~\cite{gu2013beam}.

Unlike polynomial fitted functions, which are not guaranteed to be concave and may exhibit unrealistic behavior outside the fitted range, the MEBH function preserves the expected concave shape of the beam-hardening curve, as shown in \cref{sec:BHFunctionConcavity}, and reduces the risk of unreliable extrapolation beyond that range.
As a result, it provides a more physically meaningful approximation to polychromatic attenuation over a range of path lengths.

\subsection{Concavity of the MEBH Function}
\label{sec:BHFunctionConcavity}

\noindent\textbf{Proposition.}
The function $h_{\mathbf{c}}(p)$ in \eqref{eq:BHfittedfunction} is concave in $p$.
This is a standard property of the negative logarithm of a positive sum of exponentials; we include the proof for completeness.

\noindent\textit{Proof:}
Define
\begin{equation}
S(p)=\sum_{i=1}^{N}\exp\!\left(-i c_0 p-c_i\right),
\end{equation}
so that $h_{\mathbf{c}}(p)=-\log S(p)$.
It therefore suffices to show that $\log S(p)$ is convex.
The first and second derivatives of $S(p)$ are
\begin{align}
S'(p)&=\sum_{i=1}^{N}(-i c_0)\exp\!\left(-i c_0 p-c_i\right), \\
S''(p)&=\sum_{i=1}^{N} i^2 c_0^2 \exp\!\left(-i c_0 p-c_i\right).
\end{align}
Hence,
\begin{equation}
\frac{d^2}{dp^2}\log S(p)
=
\frac{S''(p)S(p)-\big(S'(p)\big)^2}{\big(S(p)\big)^2}.
\end{equation}
Now define
\begin{equation}
\pi_i(p)=\frac{\exp(-i c_0 p-c_i)}{\sum_{j=1}^{N}\exp(-j c_0 p-c_j)}.
\end{equation}
Then $\pi_i(p)\geq 0$ and $\sum_{i=1}^{N}\pi_i(p)=1$, so
\begin{equation}
\frac{d^2}{dp^2}\log S(p)
=
c_0^2
\left(
\sum_{i=1}^{N} i^2 \pi_i(p)
-
\left(\sum_{i=1}^{N} i\,\pi_i(p)\right)^2
\right).
\end{equation}
The quantity in parentheses is the weighted variance of $i$, which is always nonnegative.
Therefore, $\log S(p)$ is convex, and hence $h_{\mathbf{c}}(p)=-\log S(p)$ is concave in $p$.
\hfill $\square$

\subsection{Beam-Hardening Correction of the Measured Data}
\label{sec:BHCorrectionMeasured}

The MEBH function $h_{\mathbf{c}}$ is also used to correct beam hardening in the measured heat-exchanger data of Sec.~6.2 of the main paper.
The correction converts each measured projection into an approximately linear projection by inverting $h_{\mathbf{c}}$ in \eqref{eq:BHfittedfunction}, so that both datasets can be reconstructed with the standard linear MBIR forward model.
The same correction is applied to the scans of both poses, in three steps.

\noindent\textbf{Step 1: MEBH function.}
For this experiment, the parameters $\mathbf{c}$ of $h_{\mathbf{c}}$ were fitted to a pre-scan with Eq.~(11) of the main paper.
Since $h_{\mathbf{c}}$ is strictly increasing and concave (\cref{sec:BHFunctionConcavity}), it has a unique inverse.

\noindent\textbf{Step 2: inverse function.}
We tabulate $h_{\mathbf{c}}$ on $6001$ uniformly spaced path lengths $p\in[0,60]$\,mm and compute $h_{\mathbf{c}}^{-1}(y)$ for each measured value $y=-\log(I/I_0)$ by linear interpolation in this table; values above the table are extrapolated linearly with the slope at its end.

\noindent\textbf{Step 3: correction of the projections.}
The corrected projection is
\begin{equation}
\label{eq:BHCorrection}
\tilde{y} = \mu_{\mathrm{ref}}\, h_{\mathbf{c}}^{-1}(y), \qquad \mu_{\mathrm{ref}} = \frac{h_{\mathbf{c}}(p_{\mathrm{ref}})}{p_{\mathrm{ref}}},
\end{equation}
with $p_{\mathrm{ref}}=2$\,mm, a typical steel path length of the part; $\mu_{\mathrm{ref}}$ only sets the gray scale of the reconstruction.

\section{Pose Parameterization and Search}
\label{sec:PoseSearch}

This section provides the details of the pose search in Sec.~4.2 of the main paper.
\Cref{sec:PoseParameterization} shows why it is sufficient to search only over rotations about the $x$- and $y$-axes, and \cref{sec:PoseSearchAlgorithm} gives the coordinate-descent algorithm used to search over these two angles.

\subsection{Reduction to Two Rotation Angles}
\label{sec:PoseParameterization}

Let $R_z(\theta)$ denote the rotation by angle $\theta$ about the scanner rotation axis, which is the $z$-axis in our coordinate system.
Any 3D rotation of the object can be written as
\begin{equation}
R = R_z(\psi)\,R_y(\beta)\,R_x(\alpha) = R_z(\psi)\,R(\alpha,\beta)
\end{equation}
for some angles $(\alpha,\beta,\psi)$, where $R(\alpha,\beta)=R_y(\beta)R_x(\alpha)$ is the parameterization of Eq.~(15) in the main paper.
We show below that the minimum EVCL over all $K$-view subsets does not depend on the initial rotation $\psi$ about the $z$-axis, so that $\psi$ can be omitted from the search.

\noindent\textbf{Effect on the views.}
During the scan, the object is rotated about the $z$-axis, so the view acquired at scan angle $\theta$ measures the object
\begin{equation}
R_z(\theta)\,R\,x_{CAD} = R_z(\theta+\psi)\,R(\alpha,\beta)\,x_{CAD}.
\end{equation}
Therefore, the view at scan angle $\theta$ of the object in pose $R$ is identical to the view at scan angle $\theta+\psi$ of the object in pose $R(\alpha,\beta)$.
When the candidate views cover the full rotation, $\psi$ only shifts the scan angles of the candidate views: each view subset $\Omega$ for pose $R$ corresponds to the shifted subset $\Omega+\psi=\{\theta+\psi:\theta\in\Omega\}$ for pose $R(\alpha,\beta)$.
Moreover, the beam-hardening and noise models depend on each view only through its projection $A_{\phi_k}x$, so they are unaffected by this shift.

\noindent\textbf{Effect on EVCL.}
Since each view-basis function is the FDK reconstruction of a single view, the view-basis function at scan angle $\theta$ for pose $R$ is the view-basis function at scan angle $\theta+\psi$ for pose $R(\alpha,\beta)$, rotated by $R_z(\psi)$.
The reference object $Rx_{CAD}=R_z(\psi)R(\alpha,\beta)x_{CAD}$ is rotated by the same $R_z(\psi)$, and inner products are invariant to a common rotation.
Hence, $R_\Omega$ and $\gamma_\Omega$ in Eq.~(7) of the main paper for the subset $\Omega$ in pose $R$ are equal to those for the shifted subset $\Omega+\psi$ in pose $R(\alpha,\beta)$ (up to voxel interpolation), and so are the corresponding EVCL values.
Consequently, $\min_{\Omega_K} EVCL(\Omega_K,Rx_{CAD})$ does not depend on $\psi$.
(When the candidate views are uniformly sampled with angular spacing $\delta$, this holds exactly when $\psi$ is a multiple of $\delta$, and approximately otherwise.)
As a result, the pose optimization reduces to a two-parameter search over $(\alpha,\beta)$.

\subsection{Search Algorithm}
\label{sec:PoseSearchAlgorithm}

\Cref{alg:PoseSearch} gives the pseudocode of the pose search.
The pose is represented by $\rho=[\rho[1],\rho[2]]=[\alpha,\beta]$, and the two angles are updated alternately by coordinate descent: in each sweep, angle $\rho[i]$ is varied over a set of candidate angles $\Theta_i$ while the other angle is held fixed.
Each candidate pose is scored by $\mathrm{SelectViews}$, which solves the inner minimization of Sec.~4.1 of the main paper for the rotated CAD model and returns the selected subset of $K$ views together with its EVCL value.
The search is multi-resolution: at the initial step size $\Delta_0$, each angle is searched over the full range $[-180^\circ,180^\circ)$, and at finer step sizes, only the nine angles within $\pm 4\Delta$ of the current estimate are searched.
The step size is halved whenever a sweep over both angles leaves the pose unchanged, and the search stops when $\Delta<\Delta_{\min}$.

\begin{algorithm}[t]
\caption{EVCL Pose and View Selection}\label{alg:PoseSearch}
\small
\renewcommand{\algorithmicrequire}{\textbf{Input:}}
\renewcommand{\algorithmicensure}{\textbf{Output:}}
\renewcommand{\algorithmiccomment}[1]{\hfill$\triangleright$~#1}
\begin{algorithmic}[1]
\REQUIRE CAD model $x_{CAD}$, number of views $K$, initial step size $\Delta_0$, minimum step size $\Delta_{\min}$
\ENSURE pose $R^\ast$ and view subset $\Omega_K^\ast$
\STATE $\rho^\ast \leftarrow [0^\circ,0^\circ]$ \COMMENT{$\rho^\ast=[\alpha^\ast,\beta^\ast]$}
\STATE $\Delta \leftarrow \Delta_0$
\WHILE{$\Delta \ge \Delta_{\min}$}
\STATE $\mathrm{improved} \leftarrow$ \FALSE
\FOR[$i=1$: $\alpha$, $i=2$: $\beta$]{$i = 1, 2$}
\IF[full range]{$\Delta = \Delta_0$}
\STATE $\Theta_i \leftarrow \{-180^\circ,-180^\circ+\Delta,\ldots,180^\circ-\Delta\}$
\ELSE[local window]
\STATE $\Theta_i \leftarrow \{\rho^\ast[i]-4\Delta,\rho^\ast[i]-3\Delta,\ldots,\rho^\ast[i]+4\Delta\}$
\ENDIF
\FOR[score each candidate]{$\omega \in \Theta_i$}
\STATE $\rho' \leftarrow \rho^\ast$; \ $\rho'[i] \leftarrow \omega$ \COMMENT{change angle $i$ only}
\STATE $(\Omega[\omega],L[\omega]) \leftarrow \mathrm{SelectViews}(R(\rho')\,x_{CAD};K)$
\ENDFOR
\STATE $\omega^\ast \leftarrow \argmin_{\omega \in \Theta_i} L[\omega]$
\IF{$\omega^\ast \neq \rho^\ast[i]$}
\STATE $\mathrm{improved} \leftarrow$ \TRUE
\ENDIF
\STATE $\rho^\ast[i] \leftarrow \omega^\ast$; \ $\Omega_K^\ast \leftarrow \Omega[\omega^\ast]$ \COMMENT{keep best pose}
\ENDFOR
\IF[refine the step]{\NOT $\mathrm{improved}$}
\STATE $\Delta \leftarrow \Delta/2$
\ENDIF
\ENDWHILE
\STATE $R^\ast \leftarrow R(\rho^\ast)$
\RETURN $(R^\ast,\Omega_K^\ast)$
\end{algorithmic}
\end{algorithm}

\section{Single-View CAD Alignment}
\label{sec:SingleViewAlignment}

This section describes the practical algorithm used to align the CAD model with the scanned object using a single pre-scan projection (step 2 of the concept of operations in Sec.~5 of the main paper).
Because the object is initially placed in the scanner at an arbitrary pose, this alignment step is required before the beam-hardening parameters can be estimated.

The key challenge is to perform a reliable alignment from very limited measured data.
Since only one projection is available at angle $\theta_0$, the alignment is carried out in the projection domain rather than in the reconstruction domain.
The alignment is obtained by solving
\begin{equation}
\label{eq:CADAlignment}
\varphi^\ast = \argmin_{\varphi} d\!\left(A_{\theta_0}(\mathcal{T}_{\varphi}\, x_{CAD}), y_{\mathrm{meas}}\right),
\end{equation}
where $x_{CAD}$ denotes the CAD model, $y_{\mathrm{meas}}$ denotes the measured projection at angle $\theta_0$, and $A_{\theta_0}(\mathcal{T}_{\varphi}\, x_{CAD})$ denotes the forward projection of the transformed CAD model at the same angle.
Here, $\mathcal{T}_{\varphi}$ denotes a 3D rigid-body transform applied to the CAD model.
The transform $\mathcal{T}_{\varphi}$ is parameterized by six variables,
\begin{equation}
\varphi = (\vartheta_x,\vartheta_y,\vartheta_z,t_x,t_y,t_z),
\end{equation}
where $(\vartheta_x,\vartheta_y,\vartheta_z)$ are the rotation angles about the $x$-, $y$-, and $z$-axes, respectively, and $(t_x,t_y,t_z)$ are the translations along the three axes.
The distance metric in \eqref{eq:CADAlignment} is defined as
\begin{equation}
\label{eq:ProjectionDistance}
d(y_1,y_2) = -\mathrm{GNCC}(y_1,y_2),
\end{equation}
where $\mathrm{GNCC}(\cdot,\cdot)$ denotes the global normalized cross-correlation.

Because the cost function in \eqref{eq:CADAlignment} is not differentiable with respect to the alignment parameters $\varphi$, the optimization in \eqref{eq:CADAlignment} is solved using a two-stage search strategy.
The first stage performs a coarse global exploration of the six-parameter space using a real-coded genetic algorithm~\cite{herrera1998rcga}.
The second stage refines the coarse estimate using coordinate descent with decreasing local search ranges and step sizes.

\Cref{alg:CoarseAlignment} summarizes the coarse alignment stage.
The algorithm first samples an initial population of size $m$ from the full six-parameter search space.
Each candidate is evaluated using the projection-domain distance between the measured pre-scan and the forward projection of the transformed CAD model at angle $\theta_0$.
The best $k$ candidates are retained, and new candidates are generated by random linear combinations of selected parents.
This process is repeated for a fixed number of generations, and the final coarse alignment estimate is selected as the candidate with the minimum projection-domain distance.

\begin{algorithm}[t]
\caption{Coarse Alignment with a Real-Coded Genetic Algorithm}\label{alg:CoarseAlignment}
\small
\begin{algorithmic}
\STATE \textbf{Function}: $\text{CoarseAlignment}(x_{CAD},y_{\mathrm{meas}},A_{\theta_0};m,k,G)$
\STATE \textbf{Output}: $\hat{\varphi}$
\STATE // $\Phi$ denotes the full six-parameter search space
\STATE $\mathcal{P} \leftarrow \text{RandomSampling}(m,\Phi)$
\STATE for $g$ in $1$ to $G$ do:
\STATE \hspace{0.5cm} for $\varphi_j \in \mathcal{P}$ do:
\STATE \hspace{1.0cm} $x_j \leftarrow \text{TransformCAD}(x_{CAD},\varphi_j)$
\STATE \hspace{1.0cm} $y_j \leftarrow A_{\theta_0}x_j$
\STATE \hspace{1.0cm} $l_j \leftarrow d(y_j,y_{\mathrm{meas}})$
\STATE \hspace{0.5cm} // keep the $k$ parameter sets with minimum distance
\STATE \hspace{0.5cm} $\mathcal{P}_{\mathrm{elite}} \leftarrow \text{KeepBest}(k,\mathcal{P})$
\STATE \hspace{0.5cm} $\mathcal{P} \leftarrow \mathcal{P}_{\mathrm{elite}}$
\STATE \hspace{0.5cm} Repeat until $|\mathcal{P}| = m$:
\STATE \hspace{1.0cm} choose $\varphi_i,\varphi_j \in \mathcal{P}_{\mathrm{elite}}$ at random
\STATE \hspace{1.0cm} $a \leftarrow \text{Uniform}(0,1)$
\STATE \hspace{1.0cm} $\varphi_{\mathrm{child}} \leftarrow a\varphi_i + (1-a)\varphi_j$
\STATE \hspace{1.0cm} $\mathcal{P} \leftarrow \mathcal{P} \cup \{\varphi_{\mathrm{child}}\}$
\STATE $\hat{\varphi} \leftarrow \text{BestCandidate}(\mathcal{P}_{\mathrm{elite}})$
\STATE \textbf{return} $\hat{\varphi}$
\end{algorithmic}
\end{algorithm}

\Cref{alg:FineAlignment} summarizes the fine alignment stage.
This stage follows a similar multi-resolution coordinate-descent strategy to that used in the pose search (\cref{alg:PoseSearch}).
The algorithm initializes the local search from the coarse estimate returned by \cref{alg:CoarseAlignment}.
For each parameter, a discrete set of candidate values is evaluated while the remaining five parameters are held fixed.
The parameter is then updated to the candidate value that gives the minimum projection-domain distance, and the step size is reduced for the next refinement stage.
This procedure is repeated with decreasing local search ranges and step sizes until the step size falls below a threshold, yielding the final alignment estimate.

\begin{algorithm}[t]
\caption{Fine Alignment by Coordinate Descent}\label{alg:FineAlignment}
\small
\begin{algorithmic}
\STATE \textbf{Function}: $\text{FineAlignment}(x_{CAD},y_{\mathrm{meas}},\hat{\varphi},A_{\theta_0};\Delta_0,\tau)$
\STATE \textbf{Output}: $\varphi^\ast$
\STATE $\varphi^\ast \leftarrow \hat{\varphi}$
\STATE $\Delta \leftarrow \Delta_0$
\STATE Repeat until $\Delta < \tau$:
\STATE \hspace{0.5cm} for $i$ in $1$ to $|\varphi^\ast|$ do:
\STATE \hspace{1.0cm} $\Theta_i \leftarrow \{\varphi^\ast[i]-4\Delta,\ldots,\varphi^\ast[i]+4\Delta\}$
\STATE \hspace{1.0cm} for $\omega \in \Theta_i$ do:
\STATE \hspace{1.5cm} $\varphi^\prime \leftarrow \text{SwapParam}(\varphi^\ast,\omega,\varphi^\ast[i])$
\STATE \hspace{1.5cm} $x^\prime \leftarrow \text{TransformCAD}(x_{CAD},\varphi^\prime)$
\STATE \hspace{1.5cm} $y^\prime \leftarrow A_{\theta_0}x^\prime$
\STATE \hspace{1.5cm} $L[\omega] \leftarrow d(y^\prime,y_{\mathrm{meas}})$
\STATE \hspace{1.0cm} $\omega^\ast \leftarrow \argmin_{\omega \in \Theta_i} L[\omega]$
\STATE \hspace{1.0cm} $\varphi^\ast[i] \leftarrow \omega^\ast$
\STATE \hspace{0.5cm} $\Delta \leftarrow \Delta/2$
\STATE \textbf{return} $\varphi^\ast$
\end{algorithmic}
\end{algorithm}

\section{Effect of the Number of Realizations}
\label{sec:NumRealizations}

This section provides the results on the number of realizations $M$ referred to in Sec.~6.1 of the main paper.
As shown in Eq.~(9) of the main paper, EVCL is approximated by averaging $M$ VCL values computed from different realizations.
The choice of $M$ controls the trade-off between the accuracy of the EVCL estimate and the computation time.
In the main paper, we use $M=1$ for computational efficiency.
Here, we investigate the effect of $M$ on the selected scan-design strategy and the final reconstruction quality for the simulated hip-can data.

\begin{figure}[t]
\centering
\includegraphics[width=\columnwidth]{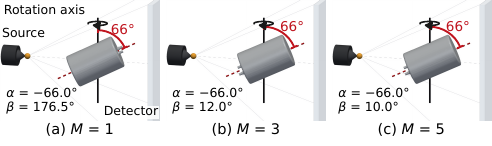}
\caption{
Comparison of EVCL-selected poses for the simulated hip-can data using different numbers of realizations.
(a) $M=1$, with $(\alpha,\beta)=(-66.0^\circ,\,176.5^\circ)$.
(b) $M=3$, with $(\alpha,\beta)=(-66.0^\circ,\,12.0^\circ)$.
(c) $M=5$, with $(\alpha,\beta)=(-66.0^\circ,\,10.0^\circ)$.
Although the selected poses are not identical, they have similar tilts of the hip-can object.
}
\label{fig:NumRealizationPose}
\end{figure}

\Cref{fig:NumRealizationPose} illustrates the EVCL-selected poses using different numbers of realizations, with $M=1$, $3$, and $5$.
Although the selected poses are slightly different, they have similar tilts.
This suggests that the EVCL pose selection is relatively stable with respect to the number of realizations.

\begin{figure}[t]
\centering
\includegraphics[width=\columnwidth]{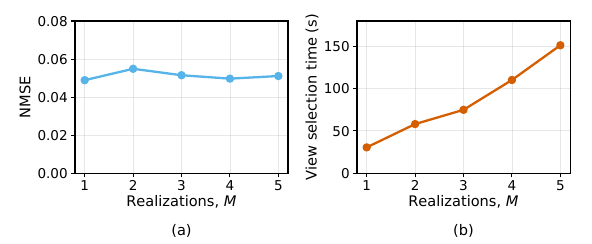}
\caption{
Effect of the number of realizations on EVCL-based scan design.
(a) NMSE reconstruction loss using the pose and views selected with different values of $M$, where $M$ is varied from $1$ to $5$.
(b) Computation time for selecting $80$ views using EVCL as a function of $M$.
The reconstruction quality is similar for the tested values of $M$, while the computation time increases almost linearly with $M$.
}
\label{fig:NumRealizationResults}
\end{figure}

\Cref{fig:NumRealizationResults}(a) shows the NMSE of the final reconstruction using the pose and views selected with different values of $M$ from $1$ to $5$.
The reconstruction quality is similar for the tested values of $M$, indicating that $M=1$ is sufficient for the purpose of pose and view selection in this experiment.
\Cref{fig:NumRealizationResults}(b) shows the computation time for selecting $80$ views using EVCL as $M$ varies from $1$ to $5$.
The computation time increases almost linearly with $M$, which can become expensive when a larger number of realizations is used.

{
    \small
    \bibliographystyle{fullnames}
    \bibliography{references}
}